\documentclass[10pt,journal,compsoc]{IEEEtran}
\usepackage[T1]{fontenc}
\usepackage{amsmath,amssymb}
\usepackage{graphicx}
\usepackage{booktabs}
\usepackage{tabularx}
\usepackage{xcolor}
\usepackage{url}
\usepackage[nocompress]{cite}
\usepackage{eso-pic}
\newcommand{\IEEEnotice}{This work has been submitted to the IEEE for possible publication. Copyright may be transferred without notice, after which this version may no longer be accessible.}
\makeatletter\g@addto@macro{\UrlBreaks}{\do\-}\makeatother

\newcommand{\AccGbsAtSme}{8.9}
\newcommand{\AccMbAtSme}{2.1}
\newcommand{\AmdCoverMin}{5{,}120}
\newcommand{\AmdCoverUs}{2}
\newcommand{\AmdDemandTbs}{19.5}
\newcommand{\AmdGrid}{16{\times}16}
\newcommand{\AmdGridLim}{6.51}
\newcommand{\AmdGridR}{2{,}050}
\newcommand{\AmdHbmLim}{41}
\newcommand{\AmdHbmTbs}{8}
\newcommand{\AmdLatLim}{3.56}
\newcommand{\AmdLboundNs}{600}
\newcommand{\AmdLdsKb}{160}
\newcommand{\AmdLlcNeedTbs}{3.7}
\newcommand{\AmdTileR}{128}
\newcommand{\AmxClockGhz}{2.5}
\newcommand{\AmxLatGap}{27}
\newcommand{\AmxLthreeNeedGbs}{560}
\newcommand{\AmxResEdge}{512}
\newcommand{\AmxResR}{256}
\newcommand{\AmxShGrid}{7{\times}8}
\newcommand{\AmxShLthreeMb}{105}
\newcommand{\AmxShNeedR}{470}
\newcommand{\AmxShR}{1{,}900}
\newcommand{\Amxmany}{3.4}
\newcommand{\Amxone}{26}
\newcommand{\Amxwaitkb}{4}
\newcommand{\Bbest}{71}
\newcommand{\BwDieR}{780}
\newcommand{\BwGridLim}{4}
\newcommand{\BwGridR}{1{,}100}
\newcommand{\BwHbmLim}{31}
\newcommand{\BwLtwoNeedTbs}{2.8}
\newcommand{\BwLtwoTbs}{21}
\newcommand{\BwNarrowLim}{67}
\newcommand{\BwNarrowMeas}{66}
\newcommand{\BwNeedR}{275}
\newcommand{\BwSms}{148}
\newcommand{\Bwcover}{2{,}432}
\newcommand{\Bwdemand}{96}
\newcommand{\Bwsmembw}{128}
\newcommand{\Bwwaitkb}{228}
\newcommand{\CorBeat}{16}
\newcommand{\CorClockMhz}{500}
\newcommand{\CorDdrNs}{75 to 160}
\newcommand{\CorDmaBytes}{256}
\newcommand{\CorDmaNeed}{0.6 to 1.2\,KB}
\newcommand{\CorDmaPct}{20 to 43}
\newcommand{\CorGain}{two}
\newcommand{\CorGenNeed}{0.6 to 1.2\,KB}
\newcommand{\CorGenPct}{10 to 21}
\newcommand{\CorLcyc}{38 to 80}
\newcommand{\CorLsu}{eight}
\newcommand{\CorLsuBytes}{128}
\newcommand{\CorSlots}{16}
\newcommand{\Corcover}{32}
\newcommand{\Cordemand}{16}
\newcommand{\LimAmxMemR}{60}
\newcommand{\LimBwCopyns}{600}
\newcommand{\LimBwNarrowD}{192}
\newcommand{\LimBwSol}{78--80}
\newcommand{\LimBwWideCb}{228\,KB}
\newcommand{\LimBwWideCmin}{105\,KB}
\newcommand{\LimBwWideL}{1{,}116}
\newcommand{\LimBwWidey}{2.18}
\newcommand{\LimSmeMemL}{417}
\newcommand{\LimSmeMemR}{70}
\newcommand{\MarkAMX}{b}
\newcommand{\MarkTPU}{a}
\newcommand{\Mibest}{64}
\newcommand{\Milarge}{36--43}
\newcommand{\Ndesigns}{six}
\newcommand{\Obloaduse}{120}
\newcommand{\SmeBlockMb}{8}
\newcommand{\SmeCacheMb}{16}
\newcommand{\SmeChipTflops}{2}
\newcommand{\SmeMbRatioHi}{44}
\newcommand{\SmeMbRatioLo}{8}
\newcommand{\SmeOnchipMb}{17}
\newcommand{\SmeRegOnly}{8}
\newcommand{\SmeScaleCacheGb}{20}
\newcommand{\SmeStreamGbs}{72}
\newcommand{\SmeStreamGib}{67}
\newcommand{\SmeStreamX}{2.5}
\newcommand{\SmeUnpacked}{22--30}
\newcommand{\Smebest}{91}
\newcommand{\Smelarge}{75--76}
\newcommand{\Smeregcover}{32}
\newcommand{\Smewaitkb}{2}
\newcommand{\StAmxaccs}{4}
\newcommand{\StAmxbw}{307}
\newcommand{\StAmxceil}{13}
\newcommand{\StAmxcoreswords}{fifty-six}
\newcommand{\StAmxkc}{256}
\newcommand{\StAmxlone}{45}
\newcommand{\StAmxltwo}{56}
\newcommand{\StAmxunpiped}{53}
\newcommand{\Stltwo}{16}
\newcommand{\Stmemns}{107}
\newcommand{\TpuAdv}{138}
\newcommand{\TpuBlk}{1{,}024}
\newcommand{\TpuBlkLim}{2.28}
\newcommand{\TpuBlkMb}{4}
\newcommand{\TpuBlkR}{512}
\newcommand{\TpuPct}{33}
\newcommand{\TpuVmemMb}{16}
\newcommand{\TpuiCmemMb}{128}
\newcommand{\TpuiCover}{73{,}728}
\newcommand{\TpuiHbmGb}{8}
\newcommand{\TpuiOnchipMb}{144}
\newcommand{\Tsnocmem}{22}
\newcommand{\Tsrooffour}{99}
\newcommand{\Tsroofone}{20}
\newcommand{\Tsroofthree}{63}
\newcommand{\Tsrooftwo}{66}
\newcommand{\Tsutilfour}{33}
\newcommand{\Tsutilone}{20}
\newcommand{\Tsutilthree}{38}
\newcommand{\Tsutiltwo}{51}

\begin{document}
\AddToShipoutPictureFG*{\AtPageLowerLeft{\put(0,22){\makebox[\paperwidth][c]{\parbox{\textwidth}{\centering\footnotesize\IEEEnotice}}}}}

\title{Feeding the Tensor Unit: A Latency Limit for the Roofline Model}

\author{Sameh~Galal%
\IEEEcompsocitemizethanks{\IEEEcompsocthanksitem S.~Galal is with Tensorica Inc.\protect\\
E-mail: sameh@tensorica.ai}%
\thanks{Disclosure: the author is the founder of Tensorica, which designs tensor-unit hardware. No Tensorica design is evaluated here. All figures are from public sources.}}

\markboth{Feeding the Tensor Unit}{Galal: Feeding the Tensor Unit}

\IEEEtitleabstractindextext{%
\begin{abstract}
A tensor unit is designed for peak performance but achieves only the rate at which its multipliers are fed. The roofline model treats this as a trade-off between compute and memory-bandwidth limits. AI's large matrix multiplications stream operands from memory. Blocking and sharing raise arithmetic intensity until units are rarely bandwidth limited, but memory latency, absent from the roofline, can limit them: each must hold operands ahead of use to stay fed while more are fetched. We add this latency limit and evaluate which limit \Ndesigns{} designs hit. At best blocking, the GPUs and TPU, holding thousands of cycles of operands, can be compute limited. By contrast, CPU-attached Intel AMX and Coral NPU, holding tens of cycles in registers, are latency limited; Apple's SME unit escapes only through its high ratio of on-chip memory to compute. The latency limit gives the minimum storage needed to stay compute limited.
\end{abstract}

\begin{IEEEkeywords}
Tensor units, matrix multiplication, utilization, roofline model, memory latency, memory bandwidth, GPU, computer architecture.
\end{IEEEkeywords}}

\maketitle
\IEEEdisplaynontitleabstractindextext
\IEEEpeerreviewmaketitle

\IEEEPARstart{A}{} tensor unit multiplies two small matrices and accumulates the result into a third one in a single instruction. It has become the standard architecture for AI acceleration: in GPUs, purpose-built accelerators, and extensions to general-purpose processors. It reuses each operand many times next to the multipliers, so more arithmetic is done per byte.

Tensor units are designed to achieve impressive performance gains. However, just filling chips with multipliers is not enough. There are significant challenges at design time, in congestion and routing, and at run time, in keeping such massive numbers of multipliers utilized simultaneously. This article is about the second. It asks what \Ndesigns{} designs deliver against what they advertise, and why.

The standard roofline model bounds what is delivered by two ceilings, the arithmetic and the memory's bandwidth times the arithmetic intensity of the work~\cite{williams2009roofline}. Two were enough while a cache could hold the data in use, and memory's latency was seldom felt. An AI workload multiplies matrices far larger than any cache: an operand is reused only inside the block that a tensor unit, or a group of units, holds, and streams from memory again for every block that needs it. Caparr\'os Cabezas and P\"uschel brought latency and buffers into the model by scheduling each program cycle by cycle~\cite{caparros2014}. We add latency as a closed-form limit for streaming tensor units that also sizes the storage removing it, and evaluate the designs by which of the three limits them.
\begin{itemize}
\item \emph{Compute limited.} The multipliers are the constraint, as advertised.
\item \emph{Bandwidth limited.} The memory cannot deliver operands at the rate the multipliers consume them, however early they are requested.
\item \emph{Latency limited.} The memory could deliver them, but the unit does not hold enough operands ahead of use to keep working while each request is answered.
\end{itemize}
The third limit is what this article adds, and it is where the designs divide. Latency limits two of the three tensor units attached to a CPU, Intel AMX and Coral NPU; the third, Apple's SME unit, escapes only because one small unit has a four-core cache and a whole chip's memory behind it. It need not limit the three accelerators, two GPUs and the TPU, which hold thousands of cycles beside the unit; bandwidth limits them only as far as their units fail to share operands. The limit is one formula, so it also says what the remedy is and what it costs: a unit must hold its demand times the memory's latency in operands ahead of use, and something must load them. We use published measurements wherever they exist and say where they do not; Coral NPU's figures are estimates.

\section*{Evaluated Tensor Unit Configurations}

\begin{figure*}[!t]
\centering\includegraphics[width=\textwidth]{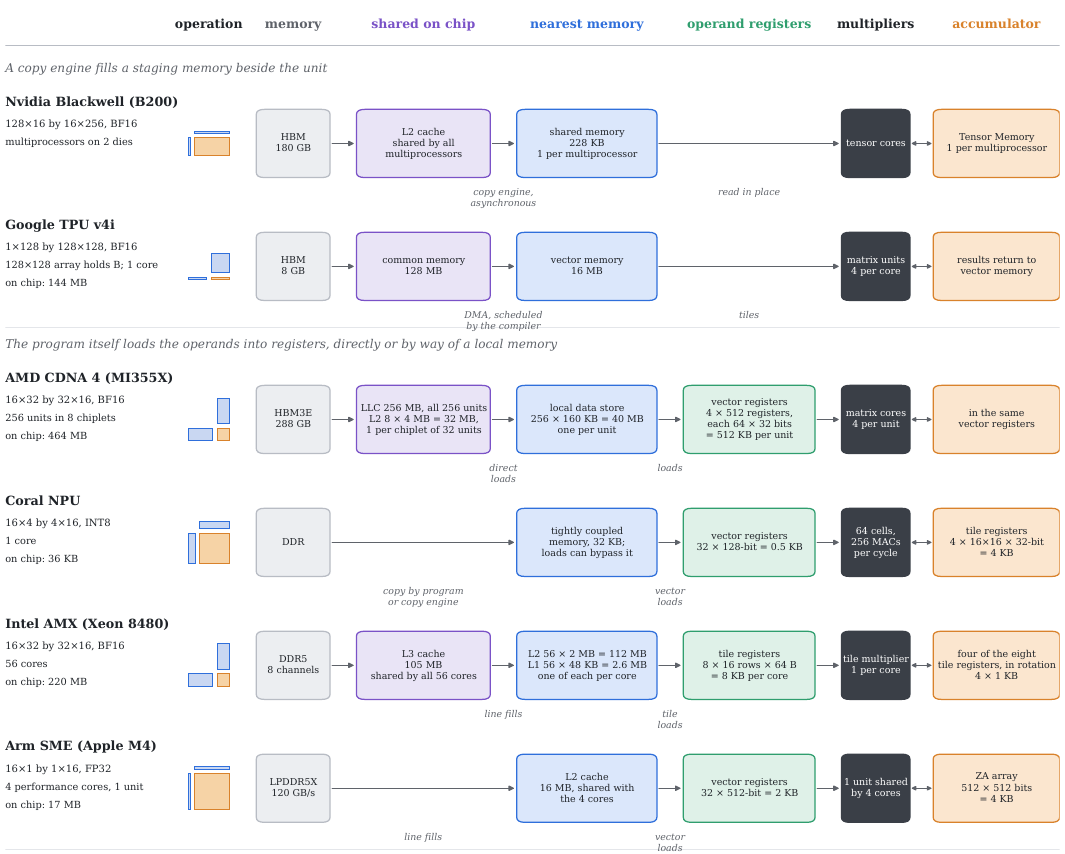}
\caption{What each tensor unit computes and how it is fed. Left: the design, its basic operation, the number of units on a chip, and its total on-chip data memory, where published; blue blocks are the operands $A$ and $B$ and the orange block is the accumulator $C$, each design to its own scale. Right: the path of the operands from main memory to the multipliers; the text under an arrow names what moves the data. 1\,KB is 1,024 bytes.}
\label{fig:architectures}
\end{figure*}

Every tensor unit computes the same thing: it multiplies an $M{\times}K$ block $A$ by a $K{\times}N$ block $B$ and adds the result into an $M{\times}N$ block $C$. The designs differ in:
\begin{enumerate}[\renewcommand{\labelenumi}{(\alph{enumi})}\IEEEsetlabelwidth{(c)}\setlength{\labelsep}{0.4em}\setlength{\IEEElabelindent}{0pt}\setlength{\itemsep}{0pt}\setlength{\topsep}{0pt}\setlength{\parsep}{0pt}]
\item the shape of the block;
\item where $C$ is kept while it accumulates;
\item how $A$ and $B$ reach the multipliers (Fig.~\ref{fig:architectures}), which splits them into two groups:
\end{enumerate}

\noindent\textbf{1. A staging memory filled by a copy engine}\par\noindent In two designs something other than the arithmetic fills a memory beside the unit ahead of need.

\emph{i.~Nvidia Blackwell} (2024). One instruction multiplies $128{\times}16$ by $16{\times}256$ BF16 values into a $128{\times}256$ FP32 block. Both operands are read where they lie, in shared memory~\cite{semianalysis-blackwell}, of which each multiprocessor owns 228\,KB~\cite{hipkittens}. A copy engine fills that memory while the tensor cores work, and the accumulator lives in a Tensor Memory of its own, so neither result nor operands pass through the register file~\cite{semianalysis-blackwell}.

\emph{ii.~Google TPU} (v4i, 2020). Each matrix unit is a $128{\times}128$ systolic array of BF16 multipliers~\cite{jouppi2021tenlessons}. The chip has one core with four matrix units and \TpuiOnchipMb\,MB of on-chip memory, \TpuiCmemMb\,MB of it a common memory, in front of \TpuiHbmGb\,GB of HBM. DMA engines that the compiler schedules move tensors among them; the common memory was added to cut accesses to HBM~\cite{jouppi2021tenlessons}.

\noindent\textbf{2. Operands loaded by the program}\par\noindent In the other four no copy engine is at work: the program loads the operands into registers, directly or through a local memory. They differ in how many cycles of operands the unit holds at full rate: AMD's thousands, in a local data store beside deep registers, with its kernels loading two steps ahead; the other three tens, in registers.

\emph{i.~AMD CDNA~4} (MI355X, 2025). Matrix-core instructions are small, $16{\times}16$ and 32 products deep in the kernel measured here, with operands and accumulator in vector registers. A compute unit has 512\,KB of such registers and a \AmdLdsKb\,KB local data store that can be loaded directly from memory~\cite{amd-cdna4,hipkittens}. Its fastest matrix kernel accumulates a $256{\times}256$ block in half the registers and keeps two steps of operands in the local data store, half the unit's threads loading while the rest multiply~\cite{hipkittens}.

\emph{ii.~Coral NPU} (2025--26). An open RISC-V edge processor with a vector-matrix extension. It has one matrix unit. Each cycle it multiplies $8{\times}4$ by $4{\times}8$ 8-bit values into an $8{\times}8$ patch, 256 multiply-accumulates, and in four cycles it fills one of four $16{\times}16$ accumulator tiles, one tile at a time. It has no cache: operands come from a 32\,KB memory one cycle away, or directly from DRAM over the bus~\cite{coral-repos}. Its 32 vector registers hold 512 bytes, \Corcover{} cycles of operands at the \Cordemand{} bytes per cycle the unit needs when its four tiles share them. Generated code leaves its copy engine unused.

\emph{iii.~Intel AMX} (2023). Eight tile registers of 16 rows by 64 bytes. One instruction multiplies a $16{\times}32$ tile of BF16 values by a $32{\times}16$ tile into a $16{\times}16$ FP32 tile. Tiles are loaded by instructions of the host from the core's own caches. A multiply can start every 16 cycles and takes 52 to finish, so full rate needs four accumulator tiles in rotation, fed by two tiles of each operand: all eight~\cite{fixstars-amx}.

\emph{iv.~Arm SME on Apple M4} (2024). One instruction forms the outer product of two 16-element FP32 vectors and adds it into one of the four $16{\times}16$ tiles of its accumulator array: one product deep. An outer product takes four cycles, so a core must rotate all four tiles to reach the unit's rate. One unit serves the four performance cores~\cite{remke2024sme}. Its operands are in vector registers, which the program loads from the 16\,MB cache those cores share, bypassing their first-level caches.

\section*{Three Limits For Streaming AI Workloads}

The advertised rate $P$ is the number of arithmetic operations (op) the unit's multipliers and adders can perform per cycle: floating-point operations (FLOP), or 8-bit integer ones for Coral NPU. The model does not depend on their precision. The delivered rate is what a measurement reports. Their ratio is the utilization.

\textbf{Arithmetic intensity.} An instruction, or a tile assembled from several, multiplies an $M{\times}K$ block by a $K{\times}N$ block of $e$-byte elements. It performs $2MNK$ operations on $eK(M+N)$ bytes of operands, a ratio of
\begin{equation}
r=\frac{2MN}{e\,(M+N)}\quad\text{operations per byte.}
\label{eq:reuse}
\end{equation}
This is the arithmetic intensity of the work at the unit: each operand byte is reused for $r$ operations. Where the accumulator is four small tiles, as in AMX, SME, and Coral NPU, the tile is the $32{\times}32$ block they form on two operand tiles a side; for the TPU it is 128 rows against one held matrix. The count is of operands alone, which holds while the result stays in the unit. A memory that holds a block larger than the tile raises the intensity seen by the level behind it~\cite{deng2025sme}, so $r$ is taken at the level the operands stream from. Units that share operands through a common level take there the intensity of the group's block. We write $r_t$ for the intensity of a tensor unit's own block, which sharing does not change; $P$ and $W$ stay per unit.

\textbf{The compute limit.} The unit cannot exceed $P$, whatever it is fed.

\textbf{The bandwidth limit.} At its advertised rate the unit must be handed $P/r$ bytes every cycle. A memory that delivers $W$ bytes per cycle sustains $rW$ operations per cycle and no more. No storage inside the unit raises this limit. Only more intensity or a wider path does.

\textbf{The latency limit.} Memory does not answer in one cycle. If a request takes $L$ cycles to be answered and the unit consumes $P/r_t$ bytes per cycle, then $(P/r_t)L$ bytes are on their way at any moment, and the unit must have somewhere to put them. We call the most bytes of operands that can be on their way into the unit, on average, its \emph{cover} $C$: bounded by the storage that can receive them, by the transfers the path keeps outstanding, and by the schedule. Storage holding the operands in use counts only if it can also take the next ones. To run at its advertised rate a unit needs
\begin{equation}
C_{\min}=\frac{P}{r_t}\,L,
\label{eq:cover}
\end{equation}
its demand times the latency of the path. With less it delivers $C/C_{\min}$ of that rate. A unit with no room ahead loads a round of operands and uses them for $T$ cycles: they are on their way $L$ cycles in every $T+L$, so $C/C_{\min}=T/(T+L)$.

\textbf{Which limit is hit.} Together,
\begin{equation}
\frac{\text{delivered rate}}{P}\;\le\;\min\left(1,\;\frac{r\,W}{P},\;\frac{C}{C_{\min}}\right),
\label{eq:limits}
\end{equation}
taken at each memory level the operands pass through; the smallest bandwidth term applies. We call a design \emph{compute limited}, \emph{bandwidth limited}, or \emph{latency limited} by the term that is smallest. The two limits are pure numbers, so designs of any size share one map.

This formulation describes a unit streaming a product larger than its caches, in steady state. It leaves out entering a mode, starting threads, packing operands, and all work that is not matrix multiplication.

\section*{Advertised vs. Achieved Performance}

\begin{table*}[t]
\caption{Published utilization of each design on the largest matrix multiplication published for it, the two GPUs at the one size published for both, and for the TPU its makers' average over eight production models, which include work outside the tensor unit. No rate is published for Coral NPU.}
\label{tab:delivered}
\centering\footnotesize\setlength{\tabcolsep}{6pt}
\begin{tabular}{@{}llrrr@{}}
\toprule
Design & Published result & Advertised & Delivered & \% of advertised\\
\midrule
Arm SME, Apple M4~\cite{remke2024sme} & FP32 GEMM, Accelerate, performance core ($2048^3$) & 2{,}009 GFLOP/s & 1{,}512--1{,}529 & 75--76\\
Nvidia B200~\cite{hipkittens} & BF16 GEMM, whole chip ($8192^3$) & 2{,}200 TFLOP/s & 1{,}570 & 71\\
AMD MI355X~\cite{hipkittens} & BF16 GEMM, whole chip ($8192^3$) & 2{,}500 TFLOP/s & 1{,}610 & 64\\
Google TPU v4i~\cite{jouppi2021tenlessons} & eight production inference models, average & 138 TFLOP/s & $\approx$46$^a$ & 33\\
Intel AMX, Sapphire Rapids~\cite{fixstars-amx} & BF16 GEMM, one core, OpenBLAS ($4096^3$) & 3{,}482 GFLOP/s$^b$ & 914 & 26\\
Intel AMX, Sapphire Rapids~\cite{fixstars-amx} & BF16 GEMM, two sockets, 112 cores, OpenBLAS ($4096^3$) & 390 TFLOP/s$^b$ & 13.1 & 3.4\\
\bottomrule
\end{tabular}
{}
\\[2pt]\raggedright\scriptsize
$^\MarkTPU$ Derived: \TpuPct\% of \TpuAdv\,TFLOP/s, not measured.\quad
$^\MarkAMX$ The source's peak, 1,024 FLOP/cycle per core at an assumed 3.4\,GHz; delivered rates derived from its run times.
\end{table*}

Table~\ref{tab:delivered} gives each design on the largest matrix multiplication published for it, the case closest to AI workloads, and the two GPUs at the one size published for both. The highest is \Smelarge\% and the lowest \Amxmany\%.

On one matrix multiplication with the best available software, Apple's SME unit, driven by the vendor's library, delivers \Smelarge\% of its measured peak at $2048^3$; at $512^3$, where all three matrices fit in the cache the unit reads, it reaches \Smebest\%~\cite{remke2024sme}. Nvidia's B200 delivers \Bbest\% of its listed peak on a BF16 product at $8192^3$, with a kernel selected by profiling on that GPU, in a comparison by the authors of an AMD kernel library. AMD's MI355X delivers \Mibest\% at the same size, where the operands still fit its cache, and \Milarge\% at $14592^3$, where they do not~\cite{hipkittens}. Through AMX, one Sapphire Rapids core delivers \Amxone\% of its peak at $4096^3$ with an open-source library, and the 112 cores of two sockets together \Amxmany\%~\cite{fixstars-amx}.

For complete models the figures are lower, and one vendor has published a series. Google reports the average share of peak reached by eight production models on four TPU generations: \Tsutilone\%, \Tsutiltwo\%, \Tsutilthree\%, and \Tsutilfour\% from the first to TPU~v4i~\cite{jouppi2021tenlessons}. Beside it is the share of what the memory system allows, the roofline: \Tsroofone\%, \Tsrooftwo\%, \Tsroofthree\%, and \Tsrooffour\%. By its fourth generation the TPU ran at essentially all its memory could support, and that was a third of its multipliers. This is the bandwidth limit, measured. The same source measures what a block held on the chip is worth. TPU~v4i added a 128\,MB common memory in front of its HBM; without it the chip would reach \Tsnocmem\% of peak, not \Tsutilfour\%.

\section*{Which Limit Is Hit}

\begin{table*}[t]
\caption{The three limits of (\ref{eq:limits}) for each design, in the cases the published data allow. Intensity $r$ is that of the tile by (\ref{eq:reuse}) or, where blocks are held in cache or shared among units, of the level streamed from; $r_t$ is that of each tensor unit's own block. $P$ and $W$ are per unit. Bandwidth $W$ and latency $L$ are published measurements unless marked. Limits are for the best blocking the hardware allows; ``limits give'' is the smallest of the three terms. Measured figures, from Table~\ref{tab:delivered} and the text, are of published software, which need not block as modeled.}
\label{tab:three}
\centering\footnotesize\setlength{\tabcolsep}{4pt}
\resizebox{\textwidth}{!}{{\setlength{\aboverulesep}{0pt}\setlength{\belowrulesep}{0pt}\renewcommand{\arraystretch}{1.18}%
\begin{tabular}{@{}lllr|rrr|rrrrr|lrr@{}}
\toprule
\multicolumn{4}{@{}c|}{} & \multicolumn{3}{c|}{\rule{0pt}{2.5ex}\textbf{Bandwidth limit}} & \multicolumn{5}{c|}{\textbf{Latency limit}} & \multicolumn{3}{c@{}}{\textbf{Result}}\\
Design & Case & Operands stream from & \shortstack[r]{$P$\\(op/cycle)} & \shortstack[r]{Intensity $r$\\(op/B)} & \shortstack[r]{Bandwidth $W$\\(B/cycle)} & \shortstack[r]{Limit\\$rW/P$} & \shortstack[r]{Unit $r_t$\\(op/B)} & \shortstack[r]{Latency $L$\\(cycles)} & \shortstack[r]{Needed\\$C_{\min}{=}(P/r_t)L$} & \shortstack[r]{Cover\\$C$} & \shortstack[r]{Limit\\$C/C_{\min}$} & \shortstack[l]{Limited\\by} & \shortstack[r]{Limits\\give (\%)} & \shortstack[r]{Measured\\(\%)}\rule[-1.2ex]{0pt}{0pt}\\
\midrule
Nvidia Blackwell & $128{\times}256$ tiles, 148 units & HBM, through shared memory & 8{,}192 & 1{,}101 & 29.1 & 3.91 & 85.3 & 1{,}116 & 105\,KB & 228\,KB & 2.18 & compute & 100 & 71\\
Arm SME, M4 & $2048^3$ & LPDDR5X, into the cache & 512 & 70.5 & 18.5 & 2.55$^d$ & 70.5 & 417$^d$ & 3.0\,KB & $\geq$7.5\,KB & $\geq$2.55 & compute & 100 & 75--76\\
AMD MI355X & $14592^3$ & HBM, through shared caches & 4{,}096 & 2{,}048 & 13 & 6.51$^f$ & 128 & 1{,}440$^f$ & 45\,KB & 160--416\,KB$^f$ & $\geq$3.56 & compute & 100 & 36--43\\
Google TPU v4i & large product & HBM, through common memory & 131{,}072 & 512 & 585 & 2.28 & 64 & -- & -- & -- & assumed$^a$ & compute & 100 & 33$^a$\\
\midrule
Intel AMX & one core & second-level cache & 1{,}024 & 16 & 128 & 2$^b$ & 16 & 56$^e$ & 3.5\,KB & 1.9\,KB$^c$ & 0.53$^c$ & latency & 53 & 26\\
Intel AMX & 56 cores, shared blocks & DDR5, through the shared cache & 1{,}024 & 1{,}911 & 2.19 & 4.09 & 16 & 56$^e$ & 3.5\,KB & 1.9\,KB$^c$ & 0.53$^c$ & latency & 53 & 3.4$^h$\\
Coral NPU & copy engine, two buffers$^g$ & DRAM, through on-chip memory & 512 & 32 & 16 & 1 & 32 & 38--80 & 0.6--1.2\,KB & 256\,B & 0.2--0.43 & latency & 20--43 & --\\
\bottomrule
\end{tabular}}
}
\\[2pt]\raggedright\scriptsize
$^a$ Unpublished; assumed not to be the limit, as its makers call latency secondary. The unit is one core of four matrix units. Measured is the average of eight production models, not a large product~\cite{jouppi2021tenlessons}.\quad
$^b$ The tile-load path: a 1\,KB tile load can start every eight cycles~\cite{fixstars-amx}.\quad
$^c$ Nothing is loaded ahead: the \Amxwaitkb\,KB of operand tiles are on their way \StAmxltwo{} of every \Obloaduse{} cycles ($T=64$), in each core of a socket: 1.9\,KB in flight on average, not a separate store.\quad
$^d$ Intensity is that of the blocks an open library keeps in the cache, the result counted~\cite{openblas-spr}; bandwidth is the load rate measured beyond the cache~\cite{remke2024sme}; cover is what that stream holds in flight against \Stmemns\,ns, a latency measured on Sapphire Rapids and assumed here, which cancels in $C/C_{\min}=rW/P$.\quad
$^e$ Assumed: 11 cycles more than the \StAmxlone{} published for a tile load from the first-level cache.\quad
$^f$ A $\AmdGrid$ grid of the units' blocks sharing operands through the caches, assuming the last-level cache sustains the \AmdLlcNeedTbs\,TB/s this needs, which is not measured; each unit's own block alone gives 0.41. Latency is not published; we take Blackwell's \AmdLboundNs\,ns as a cross-platform proxy, since the B200's exceeds the MI300X's~\cite{chipsandcheese-b200}, not as a measured bound. Cover is the local data store, alone or with the registers not holding the accumulator.\quad
$^g$ 8-bit integer operations. Our estimate, from its designers' planning figures~\cite{coral-repos}. Cover is what the copy engine keeps in flight, \CorSlots{} beats. Bandwidth is at most one beat per cycle.\quad
$^h$ Measured on two such sockets, 112 cores, with the standard loop nest, not the grouped blocks~\cite{fixstars-amx}.
\end{table*}

\begin{figure*}[t]
\centering\includegraphics[width=\textwidth]{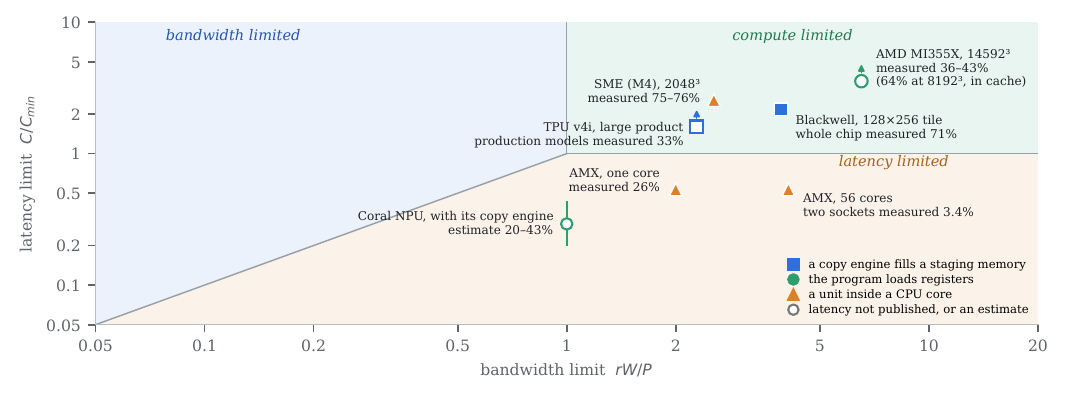}
\caption{The cases of Table~\ref{tab:three} on the map of the three limits. A design delivers at most the smaller of its two limits, or its full rate when both exceed one. Each case is placed at the memory level named in the table; a level above it may be the limit instead. The TPU's latency limit is not published; it is drawn open, at an arbitrary height above one. AMD is drawn open at the lower bound of its latency limit. SME is placed at its lower bound. The Coral NPU case is an estimate over a range.}
\label{fig:map}
\end{figure*}

Table~\ref{tab:three} applies (\ref{eq:limits}) to each design, and Fig.~\ref{fig:map} maps the cases that have both limits.

\textbf{Compute limited.} Compute limited means that neither limit is hit at the level examined, not that the advertised rate is delivered. Blackwell on its widest tile is the clearest case. At the level of one multiprocessor, its shared memory delivers \Bwsmembw{} bytes per cycle to the tensor cores, and a $128{\times}256$ tile asks for \Bwdemand~\cite{semianalysis-blackwell}. That memory holds \LimBwWideCb{} of operands. An asynchronous copy into it takes about \LimBwCopyns\,ns, \LimBwWideL{} cycles, so at its advertised rate \LimBwWideCmin{} are in flight: it has \LimBwWidey{} times the cover it needs. Yet the whole chip delivers \Bbest\%. The same source reports that kernels with four multiplies in flight stop at \LimBwSol\% of the unit's rate, so the unit's own ceiling is below the advertised one. Above the multiprocessor, streamed from HBM at this tile's intensity, the operands would be fed at \BwHbmLim\% of the advertised rate~\cite{hipkittens}. Its \BwSms{} multiprocessors sharing operands as one square block of the result reach about \BwGridR, against \BwNeedR{} needed, a limit of about \BwGridLim; the two dies' groups, at about \BwDieR{} each, then ask their L2 for \BwLtwoNeedTbs\,TB/s in all, of the \BwLtwoTbs{} measured~\cite{chipsandcheese-b200}. The model can be checked where a measurement isolates one limit: narrowed to $128{\times}64$, the tile halves its intensity and asks for \LimBwNarrowD{} bytes per cycle of a memory that delivers \Bwsmembw, a limit of \BwNarrowLim\%, against \BwNarrowMeas\% measured~\cite{semianalysis-blackwell}.

Apple's SME unit is compute limited too, for a reason that does not scale: one small unit has a four-core cache and a whole chip's memory behind it. Its registers hold \Smeregcover{} cycles of operands: enough for the \SmeCacheMb\,MB cache it reads, whose latency we take as \Stltwo{} cycles, and too few for memory, where against an access of \LimSmeMemL{} cycles they alone would give about \SmeRegOnly\%. Yet the vendor's library delivers \Smelarge\% at $2048^3$, a product three times the cache. An open library that matches it shows how~\cite{deng2025sme,openblas-spr}. It packs blocks of both operands within \SmeBlockMb\,MB of the cache, raising the intensity at memory to about \LimSmeMemR, and prefetches from the core into the cache. This is software written for the chip: a library that does not pack its blocks in the cache delivers \SmeUnpacked\% of peak beyond it~\cite{openblas-spr}. The processor fetches ahead too: loads beyond the cache run at \SmeStreamGib\,GiB/s~\cite{remke2024sme}, \SmeStreamX{} times what the blocked product needs. The cache is this unit's staging memory, and program and processor its copy engine. The price is \SmeOnchipMb\,MB of on-chip memory and \SmeStreamGbs\,GB/s of load bandwidth for \SmeChipTflops\,TFLOP/s in BF16~\cite{deng2025sme}, against \AccMbAtSme\,MB and \AccGbsAtSme\,GB/s for the same rate on the TPU. The MI355X's rate would take about \SmeScaleCacheGb\,GB.

AMD's GPU is compute limited when its units share operands. Each accumulates a $256{\times}256$ block, an intensity of \AmdTileR; as a $\AmdGrid$ grid sharing operands through the caches, they reach about \AmdGridR, and HBM's \AmdHbmTbs\,TB/s gives a limit of \AmdGridLim. Its latency limit is at least \AmdLatLim. The measured kernels share far less; unshared, the units ask for \AmdDemandTbs\,TB/s, a limit of \AmdHbmLim\%~\cite{hipkittens}. They deliver \Mibest\% at $8192^3$, where each operand comes from HBM once, and \Milarge\% at $14592^3$, by block order.

Google's TPU, one core of four matrix units, is not bandwidth limited on a large product: a $\TpuBlk$-wide block of the result, \TpuBlkMb\,MB in FP32, in its \TpuVmemMb\,MB vector memory, operands staged in its common memory, reaches an intensity of \TpuBlkR, a limit of \TpuBlkLim. Its latency limit is unpublished; its makers call latency secondary, so we take it not to be the limit.

\textbf{Bandwidth limited in practice.} At the best blocking modeled here, memory bandwidth limits no design, provided the shared caches carry the traffic: sharing moves the pressure from memory to them. Bandwidth is the limit where software does not block or share: the TPU's production models, at \Tsrooffour\% of what memory allowed~\cite{jouppi2021tenlessons}, the AMX socket's standard nest, and AMD's unshared kernels.

\textbf{Latency limited.} One AMX core is latency limited, and the source of the library that was measured shows how~\cite{openblas-spr}. Full rate needs \StAmxaccs{} accumulator tiles in rotation, and the kernel does rotate four. That leaves four of the eight tiles for operands, and a round of four multiplies uses all four, so there is nowhere to load ahead into: each round loads its tiles and then multiplies them. Reloading a tile as soon as its last multiply issues would leave at most 48 cycles, less than its load takes. Its micro-panels are larger than the first-level cache, so every tile comes from the second level. A tile load takes \StAmxlone{} cycles even from the first level~\cite{fixstars-amx}; we take \StAmxltwo{} from the second. Loading and then using gives \StAmxunpiped\%. The measurement is \Amxone\%; no published data explain the rest.

A socket of \StAmxcoreswords{} AMX cores is latency limited too. A $\AmxResEdge{\times}\AmxResEdge$ block of the result held in each core's second-level cache has an intensity of \AmxResR. As a $\AmxShGrid$ grid sharing operands through the \AmxShLthreeMb\,MB third-level cache, assumed to sustain the \AmxLthreeNeedGbs\,GB/s this needs, the cores reach about \AmxShR, against the \AmxShNeedR{} that the socket's \StAmxbw\,GB/s requires at the \AmxClockGhz\,GHz we assume under load. Bandwidth is then not the limit, and each core's latency is. Grouping raises intensity, not cover. The measured library does not group: its standard loop nest~\cite{deng2025sme} sends the result to memory and back every \StAmxkc{} steps of depth, an intensity of \LimAmxMemR{} and a limit of \StAmxceil\%. The published \Amxmany\% for 112 cores includes packing.

\textbf{An estimate: Coral NPU with and without its copy engine.} Coral NPU shows the latency limit in its plainest form: too few bytes can be on their way. No rate is published for it, but its makers publish the figures its software is planned around, and say they are assumptions, not measurements~\cite{coral-repos}: a clock of \CorClockMhz\,MHz and DRAM that takes \CorDdrNs\,ns for each \CorBeat-byte beat, \CorLcyc{} cycles. Generated code loads matrix operands from DRAM into registers with load instructions that run one at a time, each with at most \CorLsu{} beats outstanding. Then \CorLsuBytes{} bytes are in flight where \CorGenNeed{} are needed: a limit of \CorGenPct\%.

The copy engine keeps \CorSlots{} beats in flight and can fill one buffer of the on-chip memory while the unit computes on another. The block stays the $32{\times}32$ the tiles hold, so the result stays in the unit, and the engine keeps \CorDmaBytes{} bytes in flight against the same \CorDmaNeed{}: \CorDmaPct\%. The limit is then about \CorGain{} times as high, by software alone (Fig.~\ref{fig:map}).

\textbf{What the map shows.} The limit that is hit is not a property of the chip: AMD and a socket of AMX cores lose their bandwidth limits when their units share operands. The map also separates the designs by what is loaded ahead. Every design above $C/C_{\min}=1$, the TPU at an assumed height, has operands staged beside the unit ahead of need: by a copy engine or, for SME, by program and processor into a cache. Below it are AMX and Coral NPU.

\section*{Raising the Latency Limit, and Its Price}

The latency limit is raised by holding operands ahead of use, and the designs do it in two ways.

\textbf{A copy engine and a staging memory.} The unit owns a memory that something other than the arithmetic fills ahead of need: an asynchronous copy engine on Nvidia's GPUs, DMA engines scheduled by a compiler on the TPU~\cite{jouppi2021tenlessons}. A Blackwell multiprocessor holds \Bwcover{} cycles of operands in \Bwwaitkb\,KB of shared memory, and the TPU's core up to \TpuiCover{} cycles in its \TpuiOnchipMb\,MB of vector and common memory.

\textbf{Loading ahead in the program.} The program's own threads load operands ahead of their use, so that a load still in flight delays nothing. AMD's fastest kernels work this way~\cite{hipkittens}. It takes storage deep enough to hold what is in flight: a \AmdLdsKb\,KB local data store and 512\,KB of registers on an AMD compute unit, \AmdCoverMin{} cycles of operands or more. What decides is the last hop, from the cache to the registers: the M4's SME unit keeps \Smewaitkb\,KB of operand registers apart from its accumulators, twice what its cache's latency asks, while AMX's operands and accumulators share 8\,KB of tiles and at full rate none is free to load the next tile into.

\textbf{The price is software.} Where the program does the staging it must do, explicitly, what a cache and a register allocator do implicitly elsewhere: choose addresses in a private memory or pin registers, choose how many tiles deep to buffer, assign threads to producing and consuming, and synchronize them. The authors of a 2025 kernel library for AMD GPUs report that the fastest kernels had been hand-written in assembly, and that Nvidia's standard producer and consumer pattern was wrong for AMD~\cite{hipkittens}.

\section*{What This Evaluation Cannot Say}
The sources differ in workload, precision, matrix size, and definition of utilization, and we have not rerun any of them, so Table~\ref{tab:delivered} is not a ranking on one benchmark. The AMX figures are an open-source library's; Intel publishes no rate of its own libraries against a stated peak. In Table~\ref{tab:three} several bandwidths and latencies are single published measurements, two latencies are assumed, the SME row rests on an open library's blocks, and Coral NPU's row is an estimate. The TPU's latency is unpublished, and AMD's is a proxy, Blackwell's. The AMD, AMX socket, and TPU rows assume blocking the measured software does not use. Small-batch decoding, with one small dimension, is not evaluated. The data, sources, and script are available from the author.

\section*{Conclusions}
The roofline model treats a tensor unit's ceiling as a trade-off between compute and bandwidth. For large matrix multiplications, blocking and sharing raise intensity until memory bandwidth is rarely the limit: grouped, AMD's units need a sixth of their HBM's bandwidth, and an AMX socket loses its bandwidth limit. Sharing raises intensity across units but not any one unit's cover: each AMX core keeps its \StAmxunpiped\% latency limit, which the roofline omits. A unit must hold $(P/r_t)L$ bytes ahead of use, or its multipliers wait.

\textbf{Latency limits two of the three tensor units attached to a CPU.} One AMX core delivers \Amxone\%. Its latency limit is \StAmxunpiped\%, about two-thirds of the shortfall from peak, because all eight of its tiles are in use and nothing can be loaded ahead. Coral NPU is estimated at \CorDmaPct\% with its copy engine and \CorGenPct\% with the loads its compiler generates.

\textbf{The accelerators have room to remove the limit.} Blackwell, the TPU, and AMD's GPU hold thousands of cycles of operands in a memory beside the unit. Blackwell holds \LimBwWidey{} times the cover its latency asks, the TPU's makers call latency secondary, and AMD's store would cover \AmdCoverUs\,$\mu$s. Their price is software: kernels written for one chip by specialists.

\textbf{The remedy is cover, and where the hardware has room software can supply it.} Apple's SME unit holds no more in registers than AMX and delivers \Smelarge\% beyond its \SmeCacheMb\,MB cache, because program and processor load operands ahead into it. That cover is a four-core memory system serving one unit of \SmeChipTflops\,TFLOP/s, a thousandth of a GPU, with about ten times an accelerator's memory bandwidth per TFLOP/s and \SmeMbRatioLo{} to \SmeMbRatioHi{} times its on-chip memory: not a design that scales, and not one the architecture requires. Coral NPU's unused copy engine would give about \CorGain{} times the limit. At full rate AMX has no such room: all eight tiles are in use.

\textbf{The limits are ceilings, and gaps remain.} Blackwell, SME, and AMD's GPU deliver \Bbest\%, \Smelarge\%, and \Milarge\% where no limit is hit, and AMX falls \AmxLatGap{} points short of its latency limit. No source attributes them or gives the clock.

This framework is meant to inform design. The three limits say what a tensor unit needs to stay compute limited on the large matrix multiplications that dominate AI workloads: enough intensity for the bandwidth of its memory, and enough cover for that memory's latency.

\section*{Acknowledgment}
This article was prepared with generative AI. Claude (Anthropic) was used in every section: to search for and summarize the public sources, to draft and revise the text, and to write the script that computes the tables and figures. Gemini (Google) and ChatGPT (OpenAI) were used to review drafts. The author set the questions and scope, directed the analysis, checked the calculations and sources, corrected the drafts, and is responsible for the content.

\bibliographystyle{IEEEtran}
\bibliography{refs}

\begin{IEEEbiography}[{\includegraphics[width=1in,height=1.25in,clip,keepaspectratio]{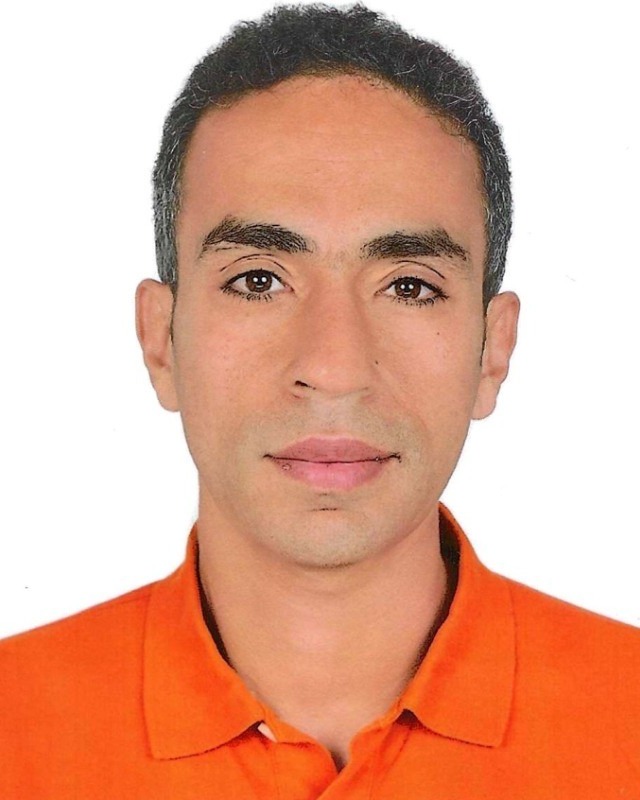}}]{Sameh Galal}
is the founder of Tensorica, where he develops AI accelerators. His research interests include computer arithmetic, energy-efficient accelerator design, and memory systems for machine learning. Galal received his Ph.D. degree in electrical engineering from Stanford University. Contact him at sameh@tensorica.ai.
\end{IEEEbiography}

\end{document}